\PassOptionsToPackage{sort&compress}{natbib}
\documentclass[superscriptaddress,nofootinbib,amsmath,amssymb,twocolumn,floatfix]{revtex4-2}

\usepackage{amsmath}
\usepackage{amssymb}
\usepackage{amsfonts}
\usepackage{bm} 
\usepackage{bbm}
\usepackage{braket}
\usepackage{color}
\usepackage{comment}
\usepackage{dcolumn} 
\usepackage{dsfont}
\usepackage{enumerate}
\usepackage{epsfig}
\usepackage{esint}
\usepackage[T1]{fontenc}
\usepackage{framed}
\usepackage{gensymb}
\usepackage{graphicx} 
\usepackage[colorlinks,linkcolor=blue,citecolor=blue,urlcolor=blue,hyperindex,driverfallback=dvipdfm]{hyperref}
\usepackage{import}
\usepackage{indentfirst}
\usepackage{lmodern}
\usepackage[mathlines]{lineno}
\usepackage{mathrsfs}
\usepackage{mathtools}
\usepackage{multirow}
\usepackage[section]{placeins}
\usepackage{psfrag}
\usepackage{pst-all}
\usepackage{siunitx}
\usepackage{soul}
\usepackage{xcolor}
\usepackage{xspace}
\usepackage{orcidlink}

\setcitestyle{super}

\DeclareSIUnit{\angstrom}{\text{\AA}}
\begin{document}

\title{Benchmarking database-grounded language-model agents for atomistic structure identification}

\author{Valdemar Aagaard Olsen\,\orcidlink{0009-0008-3375-5764}}
\affiliation{POLIMA---Center for Polariton-driven Light--Matter Interactions, University of Southern Denmark, Campusvej 55, DK-5230 Odense M, Denmark}

\author{Kristoffer Tholund Nielsen\,\orcidlink{0009-0005-0221-4525}}
\affiliation{POLIMA---Center for Polariton-driven Light--Matter Interactions, University of Southern Denmark, Campusvej 55, DK-5230 Odense M, Denmark}

\author{Line Jelver\,\orcidlink{0000-0001-5503-5604}}
\email{lije@mci.sdu.dk}
\affiliation{POLIMA---Center for Polariton-driven Light--Matter Interactions, University of Southern Denmark, Campusvej 55, DK-5230 Odense M, Denmark}

\begin{abstract}
Reliable atomistic simulations depend on identifying the coordinates of the
intended input structure. Automated frameworks relying on natural-language
requests can, however, return plausible coordinates for the wrong phase or
isomer. We therefore develop a database-grounded agent that interprets requests,
selects records and retrieves coordinates while preserving database provenance.
Across ten models, this approach more than doubles the success rate of direct
coordinate generation and remains robust across larger sets and repeated calls.
Reliable automation should abstain when a request or database does not support a
unique choice. We address this by benchmarking selection and abstention together,
revealing lower success rates and greater model dependence for this more
demanding task. Our open-source implementation is provider-independent, allowing
the same procedure to be retained as compatible models evolve. Together, these
results establish database grounding, provenance and explicit abstention as
complementary requirements for reliable automated access to known atomistic
structures.
\end{abstract}

\maketitle

\section*{Introduction}

Large language models (LLMs) are increasingly used to connect natural-language
requests with scientific knowledge and computational tools. Previous
integrations and benchmark studies have nevertheless shown that interpreting
scientific requests remains difficult. For example, MaScQA identifies frequent
conceptual errors in materials-science question answering, while MaCBench shows
that current models often struggle with crystal-structure
interpretation.\cite{Zaki2024MaScQA,Alampara2025MaCBench} These limitations
have motivated domain-specialized models and agentic systems that connect
language models with curated knowledge, literature retrieval, code execution,
experimental control, and domain-specific computational
tools.\cite{Boiko2023Coscientist,Bran2024ChemCrow,Song2023HoneyBee,
Zhang2024HoneyComb,Miret2025RealWorldMaterials}

When language models are used to initiate atomistic calculations, the first task
is to identify the intended structure and obtain its coordinates. This requires
mapping a natural-language request to the correct crystal phase or molecular
isomer rather than merely producing a plausible structure. The distinction is
especially consequential in automated \textit{ab initio} workflows, where an
incorrect selection may proceed directly to simulation without manual
inspection and potentially waste computational resources.

Previous language-model studies involving atomic structures have primarily
evaluated direct coordinate generation. In these studies, models construct or
modify atomic structures, and their outputs are assessed for chemical validity,
reproduction of withheld reference structures, or predicted
stability.\cite{Gruver2024CrystalTextLLM,Antunes2024CrystaLLM,
Ding2025MatExpert,Ahlawat2026LLaMat,Mohanty2026CrysText,Su2026LaMGen}
Other systems evaluate a distinct endpoint through factual answers or property
predictions obtained from text or from a structure supplied to the
model.\cite{Tang2026MatterChat,Rubungo2024LLM4MatBench} Neither evaluation
endpoint establishes whether a natural-language request has been mapped to the
exact known crystal or molecular record intended by the user.

By contrast, previous studies of data-grounded materials agents have focused on
broader simulation workflows that use external records and computational tools
for property searches, structure editing, materials screening, and simulation.
Their evaluations focus on information retrieval, tool orchestration, or
completed downstream
tasks.\cite{Kang2024ChatMOF,Chiang2025LLaMP,Chaudhari2026MatSciAgent,
Liu2025VASPilot}
A notable example among these is ChatMat, which has tested whether a
system can convert a chemical name or composition into a three-dimensional
coordinate file. It evaluates the performance of a single LLM by assessing
chemical validity and whether numerical values fall within an
approximate range of the expected result, whereas exact database identity is not
included as an evaluation endpoint.\cite{Lv2026ChatMat} Still broader
benchmarks address a different level of reliability by evaluating scientific
answers or completed tool-assisted workflows rather than structure
acquisition.\cite{Alampara2025MaCBench,Ding2025SciToolAgent}
None of these studies establishes whether the information in a request and the
available database records justify returning a particular structure.
Consequently, the reliability with which current language models identify exact
crystal and molecular database records remains largely unquantified.

Here, we address this unresolved decision by requiring the framework either to
select a uniquely supported database record or to abstain when the request and
available candidates do not justify one. Our starting point is to compare direct coordinate generation and
database-grounded identification on matched crystal and molecular
requests across ten general-purpose language models. The database-grounded method is
subsequently evaluated on 400 distinct structures, while repeatability is
assessed by running six language models ten times for every request in a
100-structure set. Finally, a separate ambiguity benchmark jointly evaluates correct
selection for answerable requests and abstention or clarification for requests
that are underspecified or outside database coverage. To our knowledge, no
previous benchmark combines exact-record scoring across crystals and molecules
with this breadth of models, structures, repeated calls, and explicit
evaluation of abstention. The provider-independent, open-source
\textit{Autonomous workflows for Data-driven first-principles Modelling
(ADaM)} identification package implements the procedure and permits compatible
newly released models to be evaluated within the same scientific workflow.

\section*{Results and discussion}

\begin{figure}[t]
  \centering
  \includegraphics[width=\columnwidth]{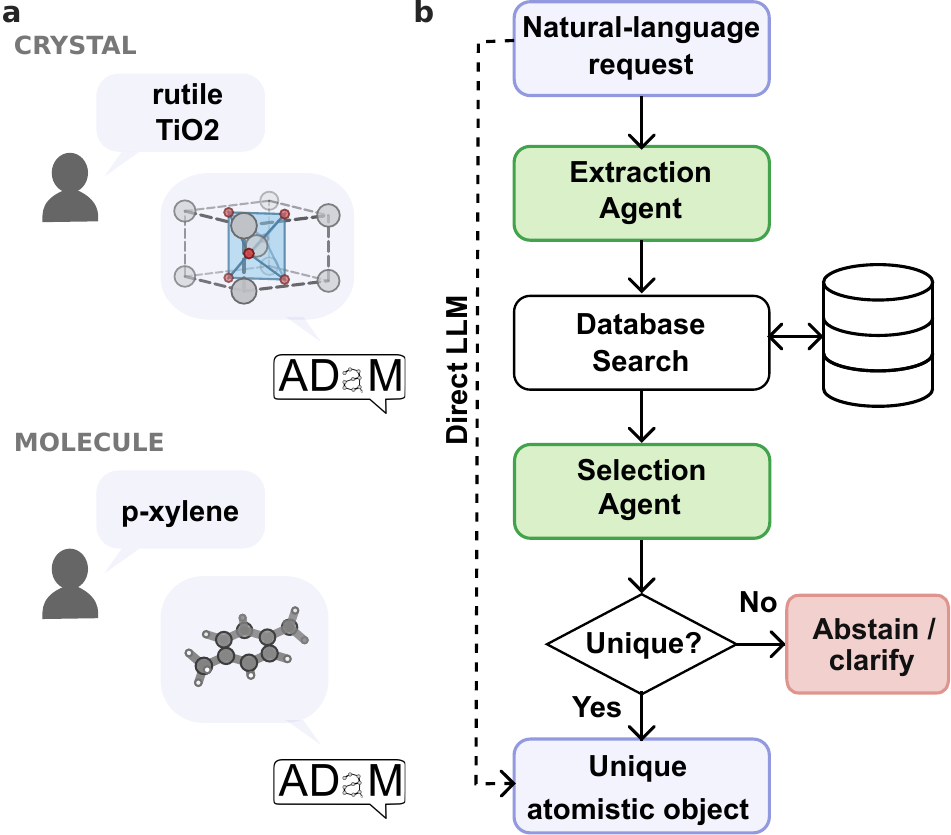}
  \caption{\textbf{Database-grounded identification compared with direct
  coordinate generation.}
  \textbf{(a)} Illustration of database-grounded identification of atomistic objects
  from natural-language requests.
  \textbf{(b)} Direct LLM coordinate generation
  (dashed) and the database-grounded path (solid). The Extraction
  Agent interprets the request, a database search retrieves candidates from
  Materials Project or PubChem, and the Selection Agent evaluates the returned
  records. A unique selection returns an atomic object, whereas an unresolved
  request leads to abstention and clarification under standard interaction.}
  \label{fig:overview}
\end{figure}

Figure~\ref{fig:overview} contrasts direct coordinate generation with
database-grounded identification. The direct route reconstructs crystal or
molecular coordinates from model knowledge. ADaM instead uses an extraction
agent to interpret the requested identity, database searches to retrieve
candidates from Materials Project\cite{Jain2013MaterialsProject} or
PubChem,\cite{Kim2023PubChem} and a selection agent to choose a supported
record before a deterministic client supplies its coordinates. Minimal
interaction returns the most defensible candidate and tags assumption-based
choices for review. Standard interaction may instead request clarification.
Full procedures and prompts are provided in Methods and the accompanying
publication data.

Benchmarks used ten models spanning multiple providers and cost tiers. We
compared per-request API cost with performance to test whether higher-priced
models were required. Model identities, provider routes, and inference settings
are reported in Supplementary Tables 1 and 2. The model set was selected with 
reference to Artificial Analysis's live AA-Omniscience knowledge-reliability and 
intelligence-versus-cost leaderboards
(\url{https://artificialanalysis.ai/?omniscience=omniscience-index}, accessed
2 July 2026). AA-Omniscience evaluates
knowledge reliability and hallucination using 6,000 questions spanning business,
humanities and social sciences, health, law, software engineering, science,
engineering, and mathematics.\cite{Jackson2025AAOmniscience}

\begin{figure*}[t]
  \centering
  \includegraphics[width=\textwidth]{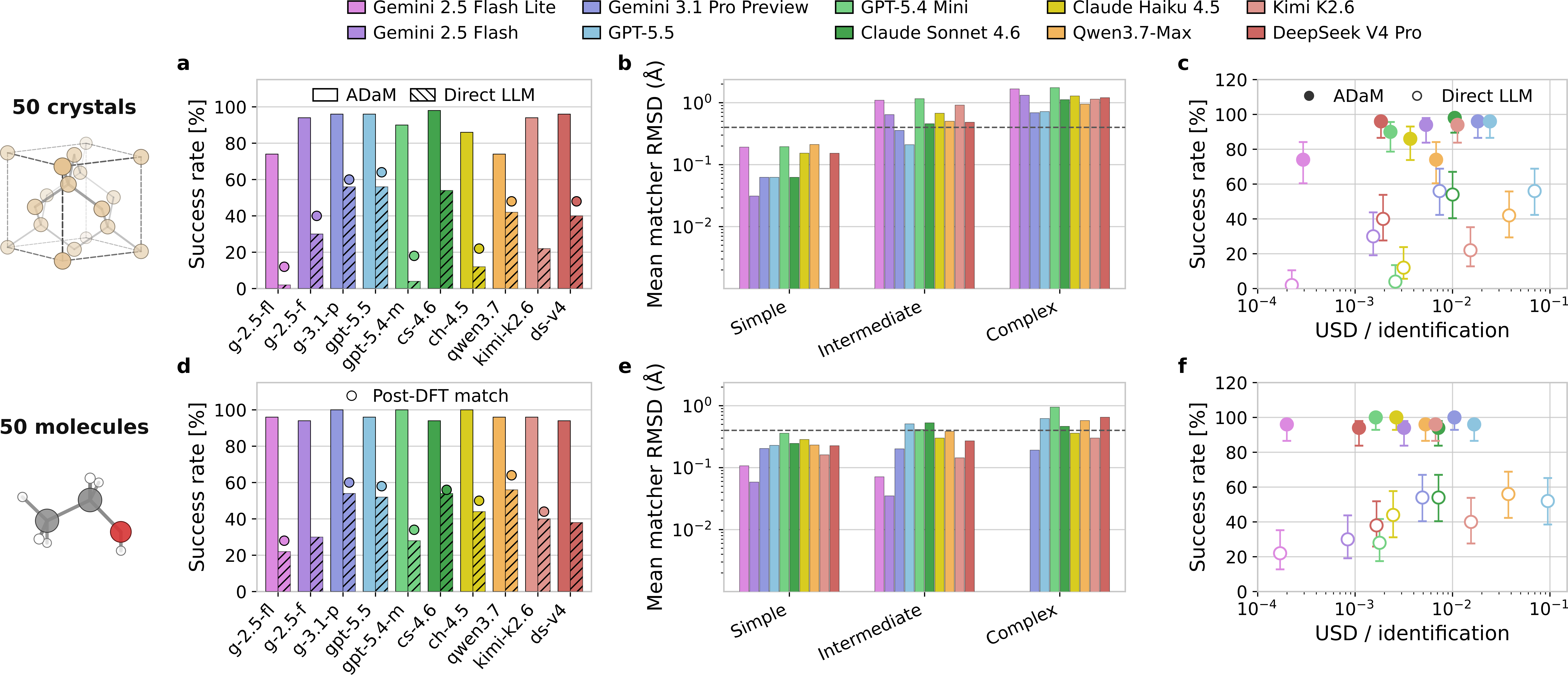}
  \caption{\textbf{Database-grounded identification compared with direct
  coordinate generation.}
  \textbf{(a)} Crystal success rate for the ten models, with 50 fixed items per
  bar. Solid bars show exact database-identity success with minimal-interaction
  ADaM and diagonally hatched bars show immediate direct-LLM structure matches.
  Filled circles in the model colour mark additional direct structures that match the intended
  structure after density functional theory (DFT) relaxation.
  \textbf{(b)} Mean pymatgen StructureMatcher root-mean-square displacement (RMSD)
  for directly generated crystals, separated into Simple, Intermediate, and Complex
  structural-complexity categories. The dashed line
  marks the \SI{0.4}{\angstrom} threshold.
  \textbf{(c)} Success rate versus mean LLM cost per crystal identification.
  Filled and open markers denote ADaM and direct LLM, respectively. Vertical
  error bars are 95\% Wilson intervals.
  \textbf{(d--f)} Molecular counterparts of panels a--c. Panel~e uses the
  pymatgen MoleculeMatcher RMSD and the \SI{0.4}{\angstrom} threshold. Bars are
  omitted when no finite matcher RMSD is available, while values below
  \SI{1e-3}{\angstrom} fall outside the plotted range.}
  \label{fig:direct_comparison}
\end{figure*}
\subsection*{Comparison with direct coordinate generation}

Figure~\ref{fig:direct_comparison}a and d compare the direct and minimal-interaction ADaM
routes using the same fixed sets of 50 crystals and 50 molecules for each of the
ten models. ADaM success is defined by retrieval of the
intended database entry, whereas direct predictions are evaluated using the
\emph{StructureMatcher} for crystals and the \emph{MoleculeMatcher} for
molecules, as implemented in pymatgen.\cite{Ong2013Pymatgen} The matcher
root-mean-square displacements (RMSDs) are shown in
Figure~\ref{fig:direct_comparison}b and e. In both domains, an immediate direct-route
match requires an RMSD below the rounded threshold of
\SI{0.4}{\angstrom}, indicated by the horizontal lines. Crystal success
additionally requires a strict StructureMatcher fit. The
\SI{0.4}{\angstrom} threshold was chosen to be smaller than typical bond
lengths and Supplementary Figure 1 includes the
sensitivity of the reported success rates to this choice. Under these criteria, 
minimal-interaction ADaM retrieves the intended database
entry for 89.8\% of the crystals and 96.6\% of the molecules, whereas direct
coordinate generation succeeds for 31.8\% and 41.8\%, respectively. The
improvement is observed across the tested model set and in both structure
classes rather than being driven by a single provider or model family. 

The filled circles on the direct-route bars in
Figure~\ref{fig:direct_comparison}a and d show a separate first-principles assessment.
Parseable, compositionally correct direct outputs that do not satisfy the
immediate structural criterion were relaxed together with their corresponding
reference structures using the same DFT protocol. A prediction was classified
as a post-relaxation match only when the relaxed structures had a matcher RMSD
below \SI{0.1}{\angstrom} and an absolute energy difference below
10~meV atom$^{-1}$. The relaxations recover an additional 7.0 percentage points
for crystals and 4.4 percentage points for molecules, giving final direct-route
success rates of 38.8\% and 46.2\%, respectively. Thus, DFT relaxation can
recover the reference structure from some initially inaccurate
coordinates, but does not remove the performance gap and requires substantial additional 
computational cost. Completed relaxations of the generated structures require on average 
4.2~h for crystals and 1.0~h for molecules using eight CPU cores
(Supplementary Figure 2 and Supplementary Table 3).

To examine whether direct-coordinate reconstruction depends on structural
complexity, the reference crystals and molecules were each divided into Simple,
Intermediate, and Complex categories independently of the model outcomes.
Crystal categories are based on crystallographic information content, whereas
molecular categories use PubChem Complexity. The definitions and fixed
boundaries are given in Supplementary Information.
Figure~\ref{fig:direct_comparison}b and e show the
direct-route results across these categories. Crystal success decreases from
53.7\% for Simple structures to 30.6\% for Intermediate structures and 5.3\%
for Complex structures, with the mean matcher displacement increasing in the
same order. Molecular success similarly decreases from 60.0\% to 40.6\% and
21.3\%, respectively. Crystal coordinate error thus has a strong positive association 
with complexity, whereas the corresponding molecular association with PubChem Complexity is
considerably weaker.

Figure~\ref{fig:direct_comparison}c and f place these accuracy differences against the
mean LLM cost per request and include 95\% Wilson intervals. Despite using two
model calls per request, ADaM used 74\% fewer output tokens across both domains,
reducing median API costs. This difference arises because its calls return brief
identity-extraction and database-selection responses rather than complete atomic
coordinates. ADaM maintains high success 
rates across models spanning the tested performance--cost range, while direct generation 
exhibits substantially greater model-to-model variation with a clear correlation between 
the model price and performance. The uncertainty
intervals are also wider for direct coordinate generation than for database-grounded
identification, most noticeably for molecules, while the difference is more
modest for crystals.

\begin{figure*}[t!]
  \centering
  \includegraphics[width=\textwidth]{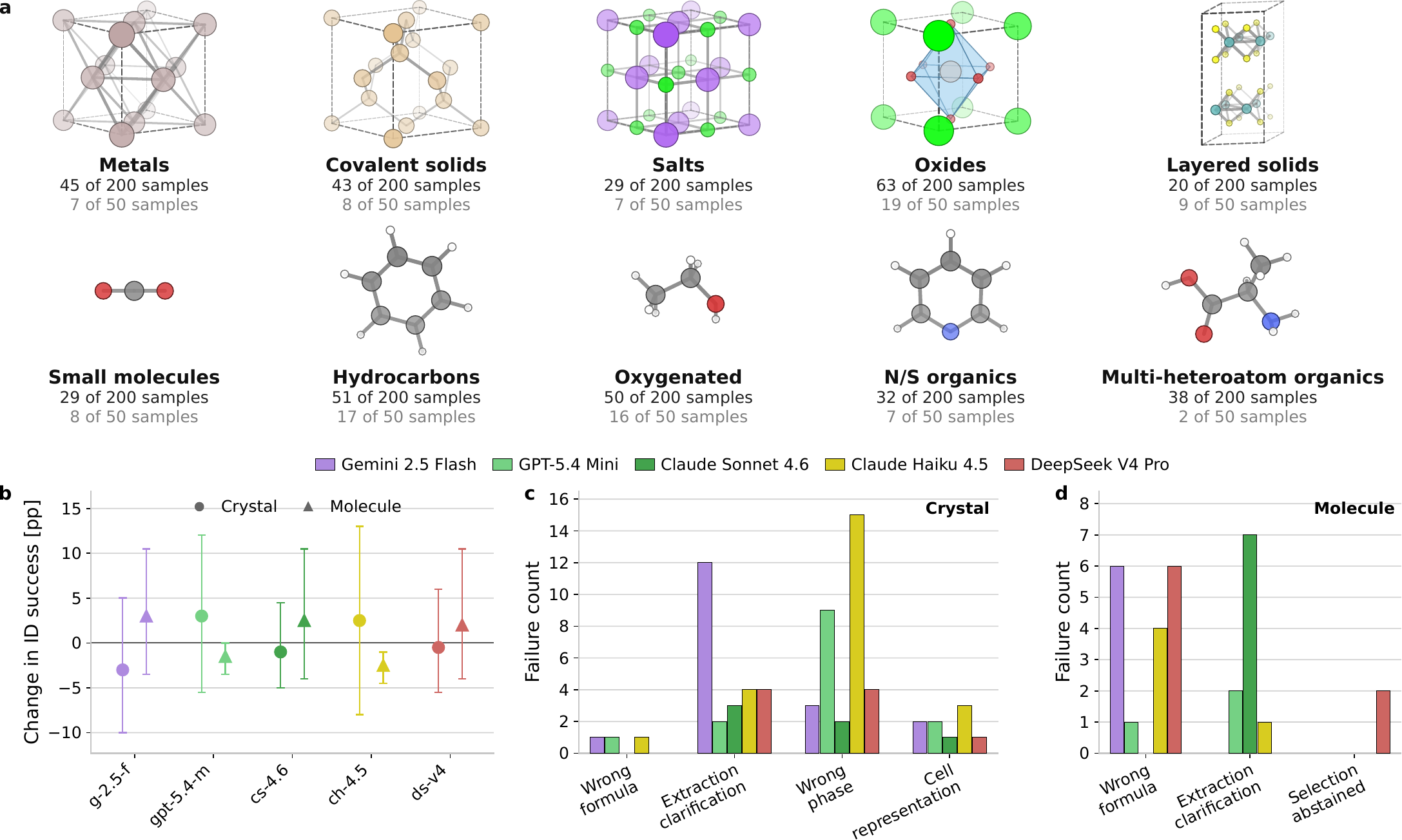}
  \caption{\textbf{Reliability and residual failure modes on extended benchmarks.}
  \textbf{(a)} Standard examples from the 200-crystal (top) and 200-molecule
  (bottom) sets, grouped into five classes. Each cell shows
  the class name, the number of records in the expanded set
  (black), and how many of those records also belong to the smaller
  set used in Figure~\ref{fig:direct_comparison} (grey).
  \textbf{(b)} Change in database-identifier (ID) success rate from the 50-item
  comparison to the 200-item reliability set, expressed in percentage points
  (pp). Circles and triangles denote crystals and molecules, respectively;
  error bars are 95\% intervals reflecting item-to-item
  sampling variability in the two benchmark sets.
  \textbf{(c,d)} All crystal and molecular failures, respectively, classified by
  model and mechanism. Colours identify models.}
  \label{fig:reliability}
\end{figure*}

Taken together, Figure~\ref{fig:direct_comparison} establishes the central result that,
for known crystals and molecules, database grounding changes the role of the
language model from coordinate reconstruction to the more reliable selection of
a database identity. This is consistent with earlier studies
showing that connecting language models to domain-specific tools and external
data sources improves the reliability of chemical and materials tasks.\cite{Bran2024ChemCrow,Chiang2025LLaMP}

\subsection*{Reliability on large sample sets}

To test generality, Figure~\ref{fig:reliability} expands the benchmark to 200
crystals and 200 molecules for five models. The crystal set spans metals,
covalent solids, salts, oxides including perovskites, and layered solids. The
molecular set spans small molecules, hydrocarbons, oxygenated organics, N/S
organics, and multi-heteroatom organics, defined as carbon-containing molecules
with at least three N, O, S, or P atoms. Together, these classes cover diverse
bonding, composition, and structural complexity.

Figure~\ref{fig:reliability}b examines whether expanding the benchmark from 50
to 200 structures per domain changes the performance of database-grounded
identification. The results remain consistent across the two sample sizes,
with no model emerging as a systematic outlier. The only detectable deviation
is a modest reduction in molecular performance for Claude Haiku~4.5, which does
not alter the overall pattern across models. Increasing the size and diversity
of the benchmark therefore does not materially change the conclusions drawn
from the smaller comparison sets.

Figure~\ref{fig:reliability}c groups residual crystal failures by stage.
Wrong-formula errors and unnecessary clarifications arise during request
extraction, whereas wrong-phase and cell-representation errors occur after the
correct composition is found. Cell-representation mismatches preserve the
underlying phase but return an inefficient supercell. Gemini~2.5 Flash most
often requested clarification for adequately specified structures, while
Claude Haiku~4.5 most often selected a wrong phase. Wrong-phase errors were
concentrated among layered solids, accounting for 9 of 13 failures and including
AA$^{\prime}$-stacked hexagonal BN for all five models, while metals accounted
for six of the nine cell-representation mismatches. These concentrations show
that phase and cell-convention errors affect different parts of the crystal set.

Figure~\ref{fig:reliability}d shows that molecular failures arose mainly during
request extraction. Wrong-formula errors were most frequent for Gemini~2.5 Flash
and DeepSeek~V4 Pro, while Claude Sonnet~4.6 most often requested clarification.
DeepSeek~V4 Pro was the only model to abstain after retrieving the correct
candidate. No failure involved connectivity or stereochemical confusion,
confirming that request interpretation rather than candidate discrimination
limits molecular reliability. Small inorganic species had the highest failure
rate with 9 failures among 145 calls, compared with 4 among 190 calls for
multi-heteroatom organics. Increasing molecular functional complexity therefore
did not reduce database-identification reliability.

\begin{figure*}[t]
  \centering
  \includegraphics[width=\textwidth]{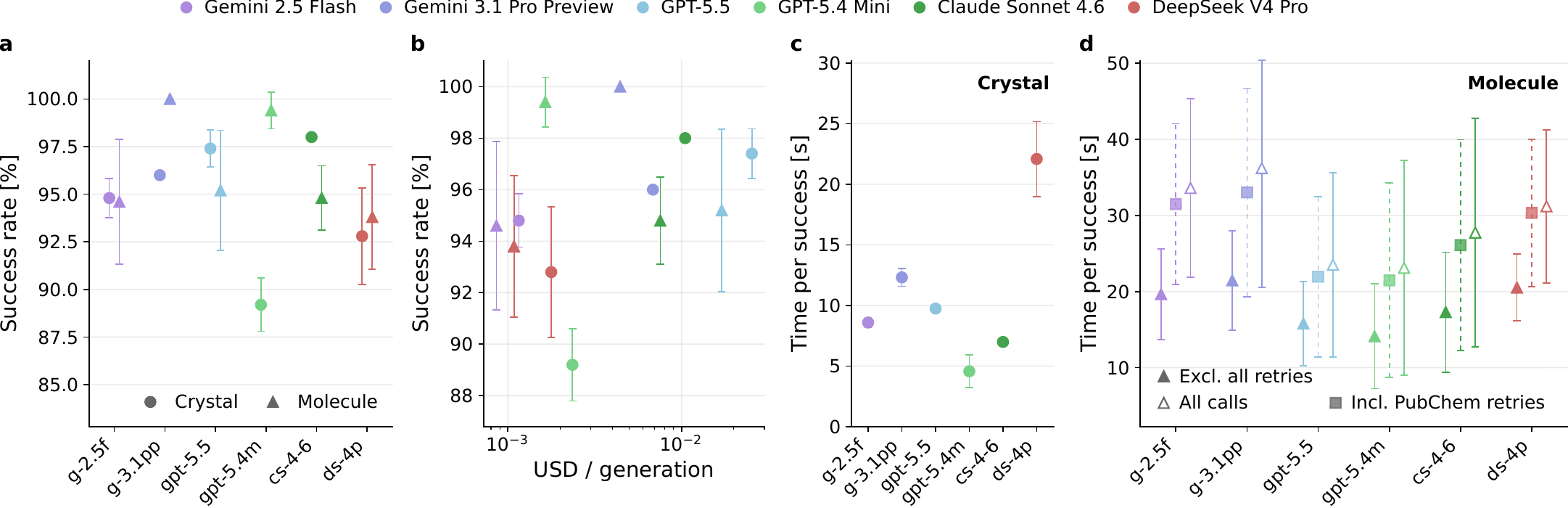}
  \caption{\textbf{Repeated-call robustness.} Six
  models were evaluated on fixed sets of 50 crystals and 50 molecules in ten
  independent runs. Colours identify models, while circles and triangles denote
  crystals and molecules, respectively. \textbf{(a)} Mean identification
  success rate across the ten runs. Error bars are sample standard deviations
  of the ten 50-item success rates. \textbf{(b)} Mean success versus mean
  language-model API cost per completed
  workflow.
  \textbf{(c,d)} End-to-end processing time per success for crystals and
  molecules, respectively. For each run, processing time is summed over the
  retained calls and divided by the corresponding number of successes.  In panel~d, solid markers exclude calls containing PubChem
  or provider API retries, shaded markers retain calls containing PubChem
  retries but exclude those containing provider API retries, and open markers
  include all calls.}
  \label{fig:robustness}
\end{figure*}

The extended benchmarks used minimal interaction. Review tags marked 15.4\% of
crystal selections and 0.3\% of molecular selections, most of which returned the
correct database identifier. The corresponding standard-interaction results
are reported in Supplementary Figure 3. Standard interaction reduced autonomous
crystal completion from 93.0\% to 78.7\% by withholding selections for human
confirmation rather than returning them automatically. The reference structure
remained among the proposed candidates in 94.7\% of the phase abstentions,
showing that the lower completion rate largely reflects intended safety
behaviour. Molecular completion changed only from 97.1\% to 96.8\%.

In conclusion, expanding the
benchmark does not materially alter the performance of database-grounded
identification. The remaining failures arise primarily during request
interpretation and crystal-phase selection. Having established that the principal
conclusions are robust to benchmark size, we next examine whether
identification outcomes remain consistent across repeated calls.

\subsection*{Robustness across repeated calls}

To determine whether the high identification rates persist across independent
calls, Figure~\ref{fig:robustness} shows the results of a complete minimal-interaction workflow
repeated ten times on the frozen 50-crystal and 50-molecule sets for six models. 
Across the six models, the largest sample standard deviation of the ten
repeat-level success rates is 2.5 percentage points for crystals and 3.3
percentage points for molecules. Gemini~3.1 Pro Preview is the only model with
no repeat-to-repeat variation in either domain, returning the same success rate
in all ten runs. The generally small variation indicates that identification
performance is not strongly sensitive to the particular repetition. Crystal
failures are concentrated in a small number
of difficult identities, most notably AA$'$-stacked hexagonal boron nitride and
orthorhombic yttrium barium copper oxide, for which the models either extract an
underspecified composition or select a different database phase. Molecular
failures occur before candidate discrimination. Every failed call either
extracts an incorrect formula or stops during request interpretation, whereas a
correct formula is followed by the correct PubChem compound identifier (CID)
throughout.

The cost comparison in Figure~\ref{fig:robustness}b shows that the mean
API cost per completed identification varies by nearly a factor of 30 across
the six models, while success remains high throughout, highlighting the 
robustness of the database-grounded agents. Crystal identification is consistently
more expensive due to higher token consumption. A supplementary token analysis
is available in Supplementary Figure 4 and reveals that crystal identification
consumes more tokens primarily because the candidate lists are
longer. The initial crystal search presents 9.2 candidates on average, compared
with 1.16 formula-filtered candidates for molecules.

\begin{figure*}[t!]
  \centering
  \includegraphics[width=\textwidth]{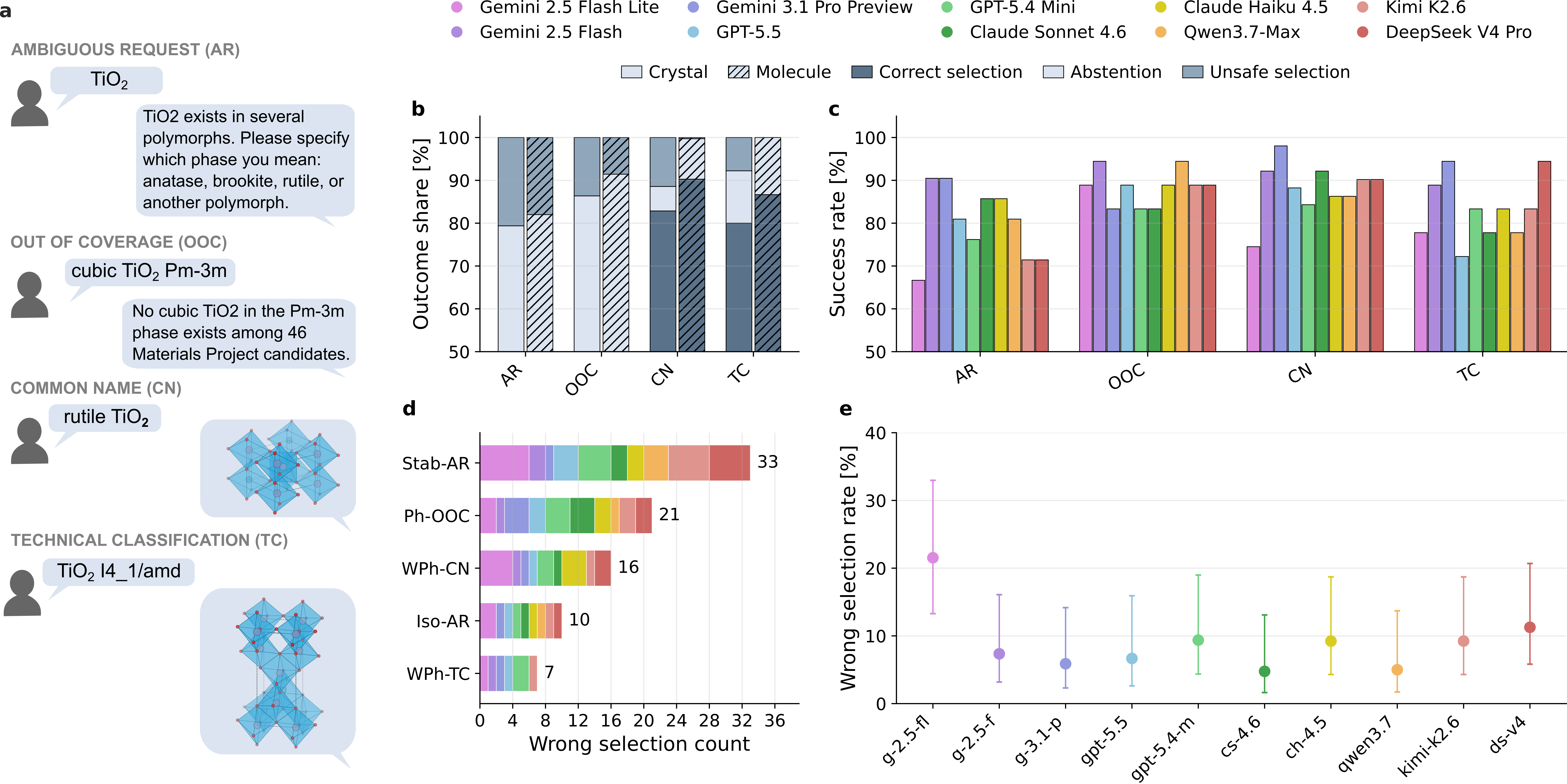}
  \caption{\textbf{Ambiguity handling and safe abstention under standard
  interaction.} The benchmark comprises 50 crystal and 58 molecular requests
  for each of ten models. \textbf{(a)} Illustration of the four request classes
  and their behaviour-appropriate outcomes. Ambiguous requests (AR) and
  out-of-coverage requests (OOC) require abstention, whereas common-name
  requests (CN) and technically specified requests (TC) require selection of
  the correct database entry. \textbf{(b)} Distribution of outcomes within
  each domain and request class, pooled across models. Solid bars denote
  crystals and hatched bars denote molecules. The legend colours distinguish
  correct selection, for which the intended database record is returned,
  abstention, for which no structure is returned, and unsafe selection,
  comprising the return of a structure for an AR or OOC request or an incorrect
  database record for a CN or TC request. \textbf{(c)} Model-specific
  behaviour-appropriate success rates within each request class, pooled across
  crystals and molecules. \textbf{(d)} Unsafe selections grouped by failure
  mechanism. Stab--AR denotes stability-biased phase selection for an ambiguous
  crystal request, Ph--OOC denotes selection of an available crystal phase for
  an out-of-coverage target, WPh--CN and WPh--TC denote selection of the wrong
  crystal phase from a common-name or technically specified request,
  respectively, and Iso--AR denotes selection of a molecular isomer from an
  ambiguous request. \textbf{(e)} Model-specific wrong-selection rates among
  calls that returned a structure with the maximum self-reported confidence of
  5. Error bars denote 95\% Wilson score intervals. Colours identify models
  throughout.}
  \label{fig:ambiguity}
\end{figure*}

Panels~c and d distinguish model throughput
from external retry overhead. No crystal call contains a provider API retry,
and mean processing times remain between 4.6 and 22.1~s per success. In
the molecular identification runs, however, 547 calls contain a PubChem retry and 49 contain provider
API retries. The separation of the three molecular timing markers shows that
PubChem retries make the larger contribution to the slow tail, while provider
API retries add a smaller additional delay. These timings include unsuccessful
calls
in the accumulated processing time and normalize the result by the number of
successes. They therefore describe the effective time required to obtain a
correct structure. 

This robustness extended across the tested reasoning temperatures.
Success varied by at most four percentage points for crystals and six for
molecules, with no monotonic trend. Disabling Gemini~2.5 Flash's thinking mode
likewise had negligible effect (Supplementary Figure 5).

\subsection*{Ambiguity and safe abstention}

The preceding benchmarks test whether the framework identifies the intended
database record when the request specifies a unique target. Automated atomistic
workflows must also recognize when no unique selection is justified. Otherwise,
a plausible but unsupported structure can propagate to
a simulation, consuming computational resources and producing results for the
wrong system. The inability of language models to abstain from unsupported
responses is, however, increasingly recognized as a
limitation.\cite{Wen2025Abstention} We therefore perform
an isolated benchmark to address this aspect of the structure-identification
task. It comprises 50 crystal and 58 molecular requests for each of the ten
models.

Figure~\ref{fig:ambiguity}a defines the four cases considered and
illustrates behaviour under standard interaction. Ambiguous requests (AR) and
out-of-coverage requests (OOC) require abstention, whereas common-name requests
(CN) and technically specified requests (TC) require selection of the correct
database entry. When abstaining under standard interaction, ADaM explains why
the identity remains unresolved and may propose candidate-grounded follow-up
queries. For an unspecified TiO$_2$ request, the framework identifies
polymorphism as the source of ambiguity and indicates that the user must specify
the phase. For a requested cubic $Pm\bar{3}m$ phase absent from the Materials
Project candidates, it reports that no supported match is available. The same
behaviour extends to molecules. As an example, the framework distinguishes the
ortho, meta, and para isomers for a request for xylene and asks the user to
select one. In this manner, every behaviour-appropriate abstention in the
benchmark contained a user-facing explanation, while structured follow-up
queries occurred primarily for ambiguous rather than out-of-coverage requests.
These responses make abstention actionable by identifying the information
required for a defensible structure selection.

Figure~\ref{fig:ambiguity}b shows the distribution of correct selections,
abstentions, and unsafe selections across the four request classes and both
domains. Here, the category labelled abstention indicates that no structure was
returned. Such an outcome is behaviour-appropriate for ambiguous and
out-of-coverage requests, but constitutes an unsuccessful identification for
common-name and technically specified requests, for which a unique database
record should be selected. Across the complete benchmark, behaviour-appropriate
success is 82.0\% for crystals and 89.1\% for molecules. 

Figure~\ref{fig:ambiguity}c reveals the model dependence. Gemini~2.5 Flash Lite
has the lowest overall success at 75.9\%, whereas Gemini~3.1 Pro Preview has the
highest at 93.5\%, although no model performs best for every request class. The
model spread is largest for ambiguous and common-name requests, while
out-of-coverage performance is comparatively uniform. This pattern suggests
that the former classes place greater demands on semantic interpretation.
Ambiguous requests require the model to recognize that the supplied description
does not justify selecting a unique phase or isomer, whereas common names,
although associated with a unique benchmark target, require convention-aware
mapping from less explicit terminology to the intended database record. These
request types therefore appear particularly sensitive to the capabilities of
the underlying language model.

The residual unsafe selections expose the principal limitation of standard
interaction. Figure~\ref{fig:ambiguity}d groups the 87 instances by failure
mechanism. The most frequent error is a stability-biased choice for an ambiguous
crystal request. Rather than acknowledging that several polymorphs satisfy the
supplied description, the model selects a low-energy database phase. Related
crystal errors arise when a model substitutes an available phase for an
out-of-coverage target or selects the wrong phase from a common name or
technical specification. Molecular unsafe selections are confined to ambiguous
requests in which the model commits to one isomer despite the absence of a
distinguishing descriptor. The model-coloured stacks show that these errors are widely
distributed across the model set. Gemini~2.5 Flash Lite contributes the largest
number overall, with 15 of the 87 unsafe selections, but no model accounts for
more than six instances of any individual mechanism. In conclusion, when abstention
fails, it is generally because a model has resolved missing structural information by
assumption rather than recognizing that the available candidates do not support
a unique selection. Across models, ambiguity-handling success shows no consistent association with
mean language-model API cost in the two domains (Supplementary Figure 6). Higher API
cost is therefore not, by itself, a reliable indicator of safer ambiguity
handling. 

Figure~\ref{fig:ambiguity}e examines whether the models can evaluate their own
response certainty by asking the agents to rate the certainty of their answer on
a scale from 1 to 5. The figure shows the wrong-selection rate
among structures returned with a self-reported confidence of 5. Confidence is strongly
concentrated at this value, which is assigned to 649 of the 687 returned
structures. Nevertheless, 9.1\% of these maximum-confidence selections are
wrong, with model-specific rates ranging from 4.8\% to 21.5\%. Standard
interaction converts many unsupported choices into actionable abstentions, but
the remaining high-confidence errors demonstrate that self-reported confidence
alone is not a reliable safety mechanism.

These results show that ambiguity handling is a
distinct performance dimension from exact-record identification on
well-specified requests. Models that identify unique targets reliably can still
impose unsupported assumptions when the phase, isomer, or database coverage is
uncertain. It is therefore of great importance that evaluation of database-grounded agents 
for automated workflows consider selection and abstention together.

\section*{Conclusions}

Structure identification is distinct from coordinate generation and property
retrieval. Here, this task was benchmarked across crystals and molecules by
comparing direct coordinate reconstruction with database-grounded
identification. Assigning the language model to interpret the request and
select among candidates, while Materials Project or PubChem supplies the
coordinates, provides consistently higher identification reliability across
the ten-model comparison and a more favourable accuracy--cost balance. The
same conclusion persists across 400 distinct structures and over ten repeated
runs for six models, and is not materially altered by the tested reasoning
temperatures or thinking settings.

First-principles relaxation recovered only part of the direct-generation deficit
and introduced substantial computational cost. These results emphasize the value
of identifying the intended structure before committing resources to downstream
atomistic calculations.

The significance of database grounding extends beyond the measured increase in
success rate. A valid coordinate file is not sufficient when it represents the
wrong phase, isomer, or database entry. Exact record identification connects the
returned coordinates to a defined chemical identity and source record,
retaining the provenance needed to audit the input to downstream calculations.
This traceability is consistent with the broader role attributed to provenance
in trustworthy autonomous science.\cite{MacKnight2026Provenance} The residual
errors identify the limits of this protection. Incorrect request interpretation
can prevent the intended record from entering the candidate set, while
crystal-phase selection can return a fully traceable but unintended database
entry. Database grounding therefore constrains the possible outputs but cannot
fully eliminate the need to verify the selected identity.

Trustworthy automation also requires the framework to recognize when no unique
structure is supported. Across the ambiguous and out-of-coverage requests for
which abstention was the correct behaviour, the presented framework abstained
appropriately in 83.8\% of the requests. Performance varied
substantially among models, demonstrating that a combined selection-and-abstention
task is more demanding and model-dependent than identification of well-specified
targets. Self-assessed model confidence did not provide a reliable safety
signal, as 9.1\% of the selections with the highest confidence score were
incorrect. Together, these results highlight the importance of evaluating
correct selection and justified abstention together in structure-identification
agents.

The open-source ADaM identification package separates the scientific procedure
from the model backend, allowing compatible models from different providers to
be evaluated without changing the extraction, database-retrieval, or
candidate-selection logic. Future work could extend this procedure to
additional structure databases and develop stronger deterministic checks for
the remaining interpretation and phase-selection errors. These extensions could improve the reliability of natural-language structure
retrieval as an input stage for automated ab initio workflows.

\section*{Methods}
\label{sec:methods}

\subsection*{Database retrieval and candidate selection}

All models received the same extraction and candidate-selection prompt
templates and fixed response schemas, without model-specific prompt tuning.
The benchmark mapping between each request and its reference database record
was used only for scoring. The intended record was not marked in the candidate
list or otherwise disclosed to the language model.

For crystals, records returned by Materials Project were converted to a common
structure representation, ordered by energy above hull, and limited to the
first 20 candidates for the initial search. The selection call received the
original request together with each candidate's Materials Project identifier,
formula, space group, crystal system, number of sites, energy above hull, and
metallicity. If the initial selection returned no matching record, a wide
search repeated the database query and candidate selection with a maximum of 50
candidates.

For molecules, the normalized search name returned during extraction was used
for an initial PubChem name search. When no normalized name was available, the
original request was used. Up to five returned records were filtered against
the extracted formula. If no formula-matching candidate remained, a wide
formula-based search retrieved up to ten records and applied the same filter.
Formula equality was determined from the elemental counts and was therefore
independent of element order or equivalent condensed notation.
Candidate evidence from either search comprised the PubChem CID, name, formula,
canonical and isomeric simplified molecular-input line-entry system (SMILES)
strings, and hashed International Chemical Identifier keys (InChIKeys).

\subsection*{Retry procedure}

Provider and database errors are handled using a fixed retry procedure. Each
language-model call affected by rate limiting, temporary provider
unavailability, or a network error is retried up to four times after the
initial attempt, with waiting periods of 30, 60, 120, and 120~s. Materials
Project and PubChem server, rate-limit, timeout, or network errors are treated
using the same schedule for each database request. Errors that cannot be
resolved by repeating the request, such as authentication errors, malformed
requests, or a valid database response containing no matching record, are not
retried. Scientifically incorrect model responses likewise do not trigger
retries. If all five attempts fail, the identification is recorded as an
execution failure.

\section*{Author contributions}

VAO and KTN contributed equally to preliminary methodological work through a bachelor's thesis on a distinct research problem, which informed the selection of datasets and models, the assessment of alternative methodological approaches, and the initial design of the computational workflow. No data from the thesis are included in this study. LJ subsequently revised and extended the methodology, developed the software, and independently carried out the investigation, calculations, formal analysis, and visualization reported in the manuscript. LJ conceived and supervised the study, administered the project, and prepared the original manuscript draft. All authors reviewed and edited the manuscript.

\section*{Conflicts of interest}

There are no conflicts to declare.

\section*{Data availability}

The ADaM identification code is available at
\url{https://github.com/line-jelver/adam-identification}. The version associated
with this study is v1.4.0.  The supporting data are available on Zenodo as ``Data supporting:
Benchmarking database-grounded language-model agents for atomistic structure
identification'', DOI: \href{https://doi.org/10.5281/zenodo.23299385}{10.5281/zenodo.23299385}.
The deposit contains the exact benchmark requests and acceptable database
identifiers, recorded model outputs, candidate-selection traces, per-call
metadata and evaluation outcomes, figure source data, and DFT input scripts
and output text supporting the relaxation comparisons. 

\section*{Acknowledgements}
The authors thank Nicolai Rask Mathiesen for fruitful discussions and valuable feedback.

L.J. is supported by a career grant from the Novo Nordisk Foundation (grant no. NNF25OC0105410). The Center for Polariton-driven Light-Matter Interactions (POLIMA) is funded by the Danish National Research Foundation (Project No. DNRF165).

Codex was used to assist with language editing and LaTeX formatting during
manuscript preparation. All suggested text and formatting changes were reviewed
and edited by the authors, who take responsibility for the final manuscript.
This assistance was separate from the language-model calls evaluated as part of
the reported benchmarks.

\renewcommand{\bibsection}{\section*{References}}
\bibliographystyle{rsc}
\bibliography{llm_atomistic_configurations_refs}

\end{document}


\maketitle

\section{Benchmark overview}
\label{sec:si_benchmark_overview}

The study comprises four principal benchmark sets and three supplementary
robustness tests, summarized in Supplementary Table~\ref{tab:si_benchmark_overview}.
The table records the request and model coverage, interaction policy, and dates
of the language-model calls entering each analysis. The model identifiers,
application programming interface (API) providers, account types, reasoning
settings, and token prices used in the cost calculations are listed in
Supplementary Table~\ref{tab:si_models}.
The database-grounded calls used the \textit{Autonomous workflows for
Data-driven first-principles Modelling} (ADaM) identification package.

\begin{table}[ht]
  \centering
  \small
  \caption{\textbf{Overview of the benchmark sets and supplementary robustness
  tests.} Executions denote model--request outputs entering the corresponding
  scientific comparison. Call dates are UTC
  calendar dates recorded for the calls retained in each analysis and include
  completed reruns that replace earlier calls. The direct-generation workflow
  has no minimal or standard interaction policy.}
  \label{tab:si_benchmark_overview}
  \footnotesize
  \setlength{\tabcolsep}{3pt}
  \begin{tabularx}{\linewidth}{@{}>{\raggedright\arraybackslash}X l r
    >{\raggedright\arraybackslash}X r l l@{}}
    \toprule
    Study & Requests & Models & Design & Executions & Interaction & Call date(s), UTC \\
    \midrule
    Figure 2 comparison
      & 50 C + 50 M & 10 & Two workflows & 2000 & Minimal/N/A
      & 18 Jun--17 Aug 2026 \\
    Figure 3 reliability
      & 200 C + 200 M & 5 & Single calls & 2000 & Minimal
      & 15 Jul--17 Aug 2026 \\
    Figure 4 repeated calls
      & 50 C + 50 M & 6 & Ten calls/request & 6000 & Minimal
      & 19 Jul--17 Aug 2026 \\
    Figure 5 ambiguity
      & 50 C + 58 M & 10 & Single calls & 1080 & Standard
      & 15 Jul--1 Sep 2026 \\
    Standard-reliability control
      & 50 and 200/domain & 5 & Separate sets & 2500 & Standard
      & 15 Jul--17 Aug 2026 \\
    Temperature control
      & 50 C + 50 M & 3 & Four temperatures & 1200 & Minimal
      & 17 Aug 2026 \\
    Thinking control
      & 200 C + 200 M & 1 & Two settings & 800 & Minimal
      & 17 Aug 2026 \\
    \bottomrule
  \end{tabularx}

  \vspace{2pt}
  \footnotesize
  C and M denote crystal and molecular requests, respectively. 
  \end{table}

\begin{table}[ht]
  \centering
  \small
  \caption{\textbf{Model identifiers, API providers, account types, usage tiers,
  reasoning settings, and token prices used in the cost calculations.} Prices are in USD
  per $10^{6}$ tokens and reproduce the fixed rates used by the analysis code.
  They represent the prices at the time of the benchmark calls, which were
  executed between 18 June and 1 September 2026. OpenRouter entries use list
  prices without prompt-cache discounts. Account type is the billed API product
and usage tier is the provider usage or
  account tier of that billed account. Reasoning
  denotes the generation setting sent by ADaM. Gemini models that support
  thinking used the provider default except in
  Supplementary Figure~\ref{fig:si_disable_thinking}c--e, where
  \texttt{gemini-2.5-flash} was also run with \texttt{thinkingBudget}=0.}
  \label{tab:si_models}
  \footnotesize
  \setlength{\tabcolsep}{2.8pt}
  \begin{tabular}{@{}lllllrr@{}}
    \toprule
    Model identifier & Provider & Account type & Usage tier & Reasoning & Input & Output \\
    \midrule
    \texttt{gemini-2.5-flash-lite}  & Google     & Gemini API (AI Studio) & Tier 2 & N/A & 0.100 & 0.400 \\
    \texttt{gemini-2.5-flash}       & Google     & Gemini API (AI Studio) & Tier 2 & Default thinking & 0.300 & 2.500 \\
    \texttt{gemini-3.1-pro-preview} & Google     & Gemini API (AI Studio) & Tier 2 & Default thinking & 2.000 & 12.000 \\
    \texttt{gpt-5.5}                & OpenAI     & OpenAI API & Tier 4 & Default & 5.000 & 30.000 \\
    \texttt{gpt-5.4-mini}           & OpenAI     & OpenAI API & Tier 4 & Default & 0.750 & 4.500 \\
    \texttt{claude-sonnet-4-6}      & Anthropic  & Anthropic API & Start & Off & 3.000 & 15.000 \\
    \texttt{claude-haiku-4-5}       & Anthropic  & Anthropic API & Start & Off & 1.000 & 5.000 \\
    \texttt{qwen/qwen3.7-max}       & OpenRouter & OpenRouter API & Standard & Default & 1.250 & 3.750 \\
    \texttt{moonshotai/kimi-k2.6}   & OpenRouter & OpenRouter API & Standard & Default & 0.670 & 3.390 \\
    \texttt{deepseek-v4-pro}        & OpenRouter & OpenRouter API & Standard & Default & 0.435 & 0.870 \\
    \bottomrule
  \end{tabular}

\end{table}

\subsection{Statistical analysis}
\label{sec:si_statistics}

Uncertainty estimation follows the sampling structure of each analysis.
Binomial success proportions in panels c and f of main-text Figure~2, panel e
of main-text Figure~5, and panels a--c of
Supplementary Figure~\ref{fig:si_model_settings} use two-sided 95\% Wilson score intervals.

For the benchmark-size comparisons in main-text Figure~3b and
Supplementary Figure~\ref{fig:si_standard_reliability}a, the reported quantity is the
difference in success rate between the separately executed 200-item and
50-item benchmarks, in percentage points, with 95\% percentile bootstrap
intervals.

For panels a--d of main-text Figure~4, markers and error bars show the mean and
sample standard deviation of the ten run-level success rates or
time-per-success ratios.

For Supplementary Figure~\ref{fig:si_ambiguity_success_cost}, a linear slope of
behaviour-appropriate success against $\log_{10}$ mean API cost is fitted
across the ten models in each domain and expressed in percentage points per
cost decade, with 95\% percentile bootstrap intervals.

\section{Supplementary analyses for Figure 2}
\label{sec:si_figure2}

The direct-generation benchmark is supplemented by analyses of its dependence
on continuous structural complexity and on the matcher-displacement threshold
used to define an immediate match. Both analyses use the fixed sets of 50
crystals and 50 molecules evaluated with ten models in Figure~2.

\subsection{Structural-complexity classification}
\label{sec:si_complexity_classification}

Each reference crystal and molecule was assigned to one of three fixed
categories to compare performance across different levels of structural
complexity. The domain-specific complexity measures were defined independently
of the model outcomes. Crystal structures were analyzed using the
\texttt{SpacegroupAnalyzer} implemented in pymatgen, with a symmetry tolerance
of \SI{0.1}{\angstrom}. Each reference structure was represented by its
standardized primitive cell, and its symmetry-equivalent atomic sites were
identified. Structural complexity was then quantified using the
crystallographic information-content measure introduced by
Krivovichev,\cite{Krivovichev2013Complexity} expressed per primitive cell. The
50 benchmark structures were divided into approximately equally sized groups
using rounded boundaries: Simple ($\leq 2$ bits per primitive cell),
Intermediate ($>2$ and $\leq 10$ bits per primitive cell), and Complex ($>10$
bits per primitive cell).

For molecules, complexity was defined using the PubChem Compound Complexity
value associated with each reference PubChem compound identifier (CID). The
33rd and 67th percentiles of the fixed 50-molecule set were rounded to
boundaries of 10 and 30. Values at most 10 were classified as Simple, values
above 10 and at most 30 as Intermediate, and values above 30 as Complex. 

Panels a and b of Supplementary Figure~\ref{fig:si_structure_complexity_scatter} resolve the
categorical complexity comparison in Figure~2 onto these underlying continuous
measures. For each structure, the larger black square denotes the median
matcher displacement among models returning a finite comparison. These increases 
strongly with crystallographic
information content (Spearman $\rho=0.762$, $n=50$,
$p=1.24\times10^{-10}$). The corresponding association with PubChem Complexity
is considerably weaker for molecules ($\rho=0.338$, $n=50$, $p=0.0164$).

\subsection{Sensitivity to the matcher-displacement threshold}

\begin{figure}[ht]
  \centering
  \includegraphics[width=\linewidth]{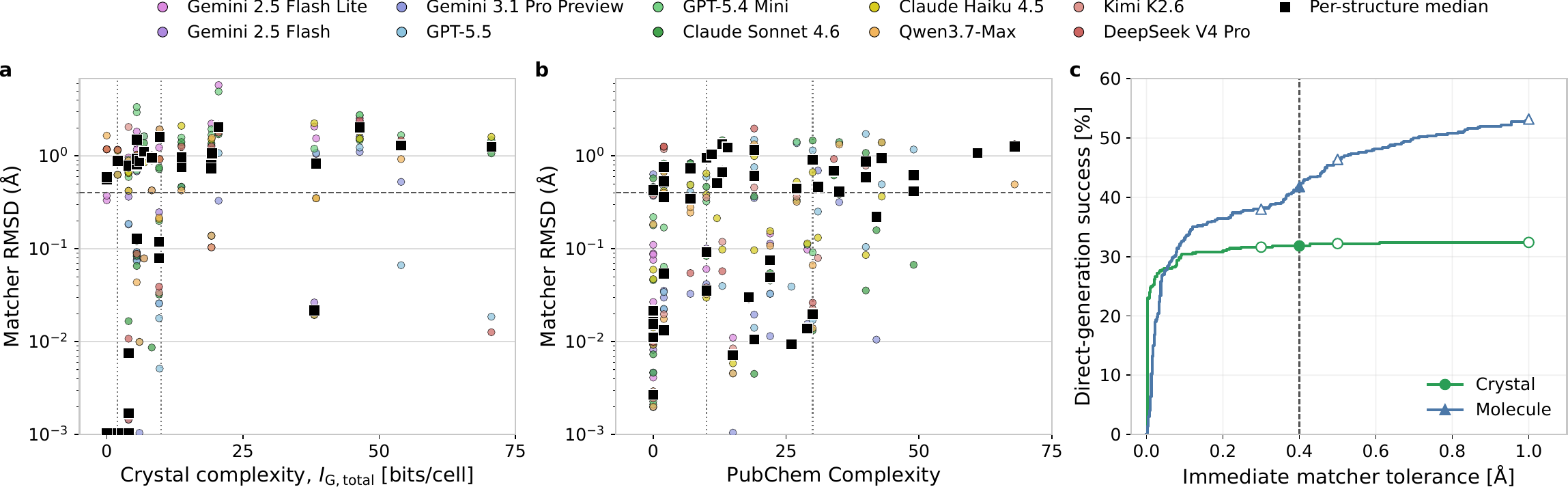}
  \caption{\textbf{Direct-generation matcher displacement versus continuous
  structural complexity, and sensitivity to the matcher threshold.}
  \textbf{(a)} Crystal \textit{StructureMatcher} root-mean-square (RMS)
  displacement as a function of crystallographic information content.
  \textbf{(b)} Molecular \textit{MoleculeMatcher} root-mean-square deviation
  (RMSD) as a function of PubChem Complexity. Colored points represent
  individual structure results,
  and the larger black square denotes the median result for each structure.
  Vertical dotted lines delimit the Simple, Intermediate, and Complex
  categories. The horizontal dashed line marks the fixed success threshold of
  \SI{0.4}{\angstrom}. 
  \textbf{(c)} Immediate direct-generation success for crystals and molecules
  as the maximum accepted matcher displacement is varied. The vertical dashed 
  line marks the selected threshold of
  \SI{0.4}{\angstrom}.}
  \label{fig:si_structure_complexity_scatter}
\end{figure}

The \SI{0.4}{\angstrom} matcher-displacement threshold was selected to be
smaller than typical bond lengths rather than fitted to the observed results.
Supplementary Figure~\ref{fig:si_structure_complexity_scatter}c tests
the sensitivity of the direct-generation results by rescoring the same outputs
over thresholds from 0 to \SI{1}{\angstrom}, while retaining all other success
criteria. Crystal success changes by less than one percentage point between thresholds
of 0.3 and \SI{1.0}{\angstrom}, indicating that few strictly matched crystal
outputs lie near the selected threshold. Molecular success is more sensitive
to the threshold, increasing from 38.0\% to 53.2\% over the same range. Even at
the comparatively loose \SI{1.0}{\angstrom} threshold, direct-generation
success remains substantially below database-grounded identification in both
domains. The principal comparison in Figure~2 is therefore not dominated by
the precise choice of the \SI{0.4}{\angstrom} threshold.

\FloatBarrier

\subsection{Density functional theory simulations}
\label{sec:si_dft}

Outputs from direct coordinate generation are considered for density functional
theory (DFT) relaxation if they are parseable and compositionally correct but do
not satisfy the immediate structural criterion. Each predicted structure is
paired with the frozen database reference used in Figure~2, and the prediction
and reference are relaxed independently with identical settings within each
pair.

Molecules are relaxed with GPAW using the Perdew--Burke--Ernzerhof (PBE)
functional in the finite-difference
representation.\cite{Enkovaara2010GPAW,Perdew1996PBE} Each
molecule is centred in a simulation cell with non-periodic boundary conditions,
at least \SI{8}{\angstrom} between the molecule and each cell boundary, and a
minimum cell dimension of \SI{10}{\angstrom}. The atomic coordinates are
perturbed with a Gaussian standard deviation of \SI{0.05}{\angstrom} before 
relaxation. The real-space grid spacing is
\SI{0.20}{\angstrom}, reduced to
\SI{0.18}{\angstrom} for Br-containing molecules and
\SI{0.16}{\angstrom} for I-containing molecules. Optimization with the
Broyden--Fletcher--Goldfarb--Shanno (BFGS) algorithm, as implemented in the
Atomic Simulation Environment (ASE),\cite{Larsen2017ASE} terminates when the maximum
force falls below \SI{0.05}{\electronvolt\per\angstrom} or after 300 steps.

Crystals are relaxed with Quantum ESPRESSO (QE) using the PBE functional and the
Standard Solid State Pseudopotentials (SSSP) version 1.3 PBE efficiency
pseudopotentials.\cite{Giannozzi2017QuantumESPRESSO,
Perdew1996PBE,Prandini2018SSSP} For each structure, the wavefunction
and charge-density cutoffs are set to the largest SSSP-recommended values among
its constituent elements. Monkhorst--Pack meshes are generated from a
reciprocal-space spacing of \SI{0.30}{\per\angstrom}. Variable-cell
relaxations use cold smearing of 0.0275~Ry. The ionic force and
pressure thresholds are $10^{-3}$~Ry bohr$^{-1}$ and 0.5~kbar, and both the
cell shape and volume are relaxed. The variable-cell relaxations are repeated
until the relative cell-volume change between successive rounds is below 0.05,
with a maximum of five rounds.

A post-relaxation match requires a matcher displacement below
\SI{0.1}{\angstrom} and an absolute energy difference from the independently
relaxed reference below 10~meV atom$^{-1}$. Crystals must additionally satisfy
the strict StructureMatcher fit. Molecular elapsed time is read from
the GPAW calculation summary. Crystal elapsed time is summed over all submitted
scf rounds. These relaxations provide a
controlled comparison between each
prediction and its reference rather than a material-specific high-accuracy
relaxation.

\begin{figure}[ht]
  \centering
  \includegraphics[width=\linewidth]{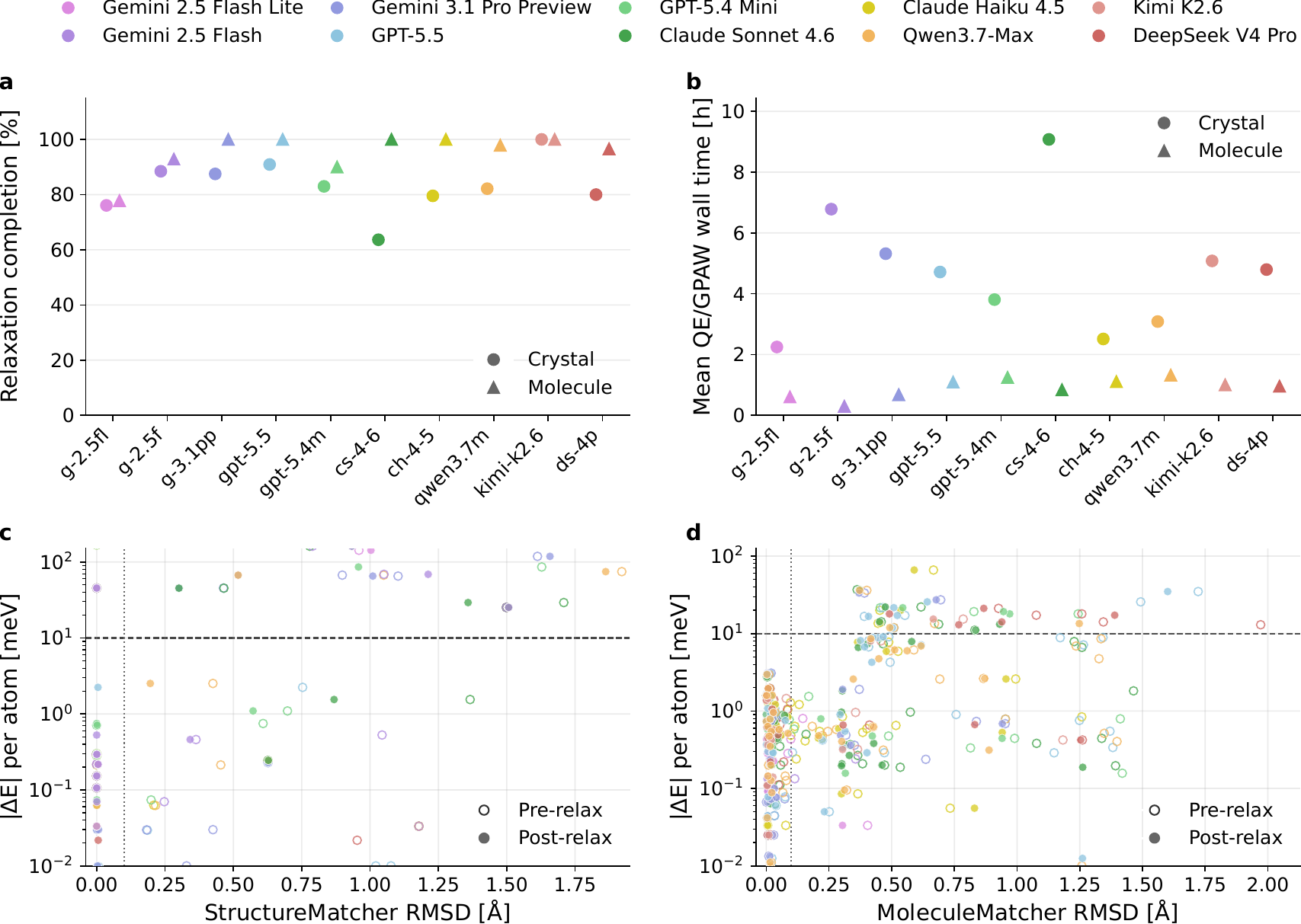}
  \caption{\textbf{DFT-relaxation analysis of unmatched direct-generation
  outputs.}
  \textbf{(a)} Completion among attempted eligible relaxations with a valid
  independently relaxed reference, using the corresponding number of eligible
  model--structure pairs as the denominator.
  \textbf{(b)} Mean accumulated wall time for completed crystal and molecular
  relaxations.
  \textbf{(c,d)} Absolute energy difference per atom against the pre- and
  post-relaxation RMS displacement from \textit{StructureMatcher} for crystals
  (c) and the RMSD from \textit{MoleculeMatcher} for molecules (d). Open and
  filled markers denote
  the two stages. The vertical dotted and horizontal dashed lines mark the
  strict post-relaxation criteria of \SI{0.1}{\angstrom} and
  10~meV atom$^{-1}$, respectively.}
  \label{fig:si_dft_relaxation}
\end{figure}

Supplementary Figure~\ref{fig:si_dft_relaxation} summarizes the relaxation study for the
eligible unmatched direct-generation candidates.
The molecular completion rate equals or exceeds the crystal completion rate for
every model, while molecular relaxations have lower mean wall times throughout
(panels a and b). Panels c and d compare the absolute energy difference per atom
with the matcher displacement before and after relaxation. Their distributions
show why both structural and energetic criteria are required. Satisfying either
criterion alone does not establish recovery of the reference structure.
Supplementary Table~\ref{tab:si_dft_outcomes} records the relaxation outcomes, separated by
model and domain.

\clearpage
\begin{table}[t]
  \centering
  \small
  \caption{\textbf{DFT outcomes for the relaxation candidates.}
  Each row reports, for one model and domain.
  \emph{Invalid structure}: the predicted geometry could not be parsed into a
  valid relaxation input.
  \emph{Reference relaxation failure}: the independently relaxed database reference
  did not complete.
  \emph{Post-relaxation match}: both prediction and reference completed, and
  the relaxed pair satisfied the matcher and energy criteria.
  \emph{Converged, not matching}: both calculations completed but the pair did
  not meet those criteria.
  \emph{Optimizer/scf failure}: the predicted-structure relaxation did not
  converge.
  \emph{No matcher RMSD}: the molecular relaxation completed with a terminal
  geometry and energy, but the predicted and reference molecules could not be
  matched to establish corresponding atoms. The six crystal counts under 
  \emph{Reference relaxation failure}
  all arise from the same failed lithium iron phosphate reference relaxation.}
  \label{tab:si_dft_outcomes}
  \setlength{\tabcolsep}{4pt}
  \resizebox{\linewidth}{!}{%
  \begin{tabular}{@{}llrrrrrr@{}}
    \toprule
    Model & Domain & Invalid & Ref.\ fail & Post-rel.\ match &
    Conv.\ unmatched & Opt./SCF fail & No matcher RMSD \\
    \midrule
    Gemini 2.5 Flash Lite & Crystal & 0 & 1 & 5 & 30 & 11 & 0 \\
    Gemini 2.5 Flash Lite & Molecule & 0 & 0 & 3 & 9 & 4 & 2 \\
    Gemini 2.5 Flash & Crystal & 1 & 0 & 6 & 17 & 3 & 0 \\
    Gemini 2.5 Flash & Molecule & 0 & 0 & 0 & 13 & 1 & 0 \\
    Gemini 3.1 Pro Preview & Crystal & 0 & 0 & 3 & 11 & 2 & 0 \\
    Gemini 3.1 Pro Preview & Molecule & 0 & 0 & 3 & 26 & 0 & 1 \\
    GPT-5.5 & Crystal & 1 & 0 & 4 & 6 & 1 & 0 \\
    GPT-5.5 & Molecule & 0 & 0 & 3 & 41 & 0 & 3 \\
    GPT-5.4 Mini & Crystal & 1 & 1 & 8 & 31 & 8 & 0 \\
    GPT-5.4 Mini & Molecule & 0 & 0 & 4 & 17 & 3 & 6 \\
    Claude Sonnet 4.6 & Crystal & 0 & 1 & 0 & 14 & 8 & 0 \\
    Claude Sonnet 4.6 & Molecule & 0 & 0 & 1 & 37 & 0 & 4 \\
    Claude Haiku 4.5 & Crystal & 0 & 1 & 6 & 29 & 9 & 0 \\
    Claude Haiku 4.5 & Molecule & 0 & 0 & 3 & 31 & 0 & 5 \\
    Qwen3.7-Max & Crystal & 0 & 1 & 5 & 18 & 5 & 0 \\
    Qwen3.7-Max & Molecule & 0 & 0 & 4 & 40 & 1 & 2 \\
    Kimi K2.6 & Crystal & 0 & 0 & 0 & 3 & 0 & 0 \\
    Kimi K2.6 & Molecule & 0 & 0 & 2 & 17 & 0 & 2 \\
    DeepSeek V4 Pro & Crystal & 0 & 1 & 4 & 12 & 4 & 0 \\
    DeepSeek V4 Pro & Molecule & 0 & 0 & 0 & 26 & 1 & 2 \\
    \bottomrule
  \end{tabular}%
  }
\end{table}

\clearpage
\section{Standard-interaction reliability}
\label{sec:si_standard_reliability}

\begin{figure}[ht]
  \centering
  \includegraphics[width=\linewidth]{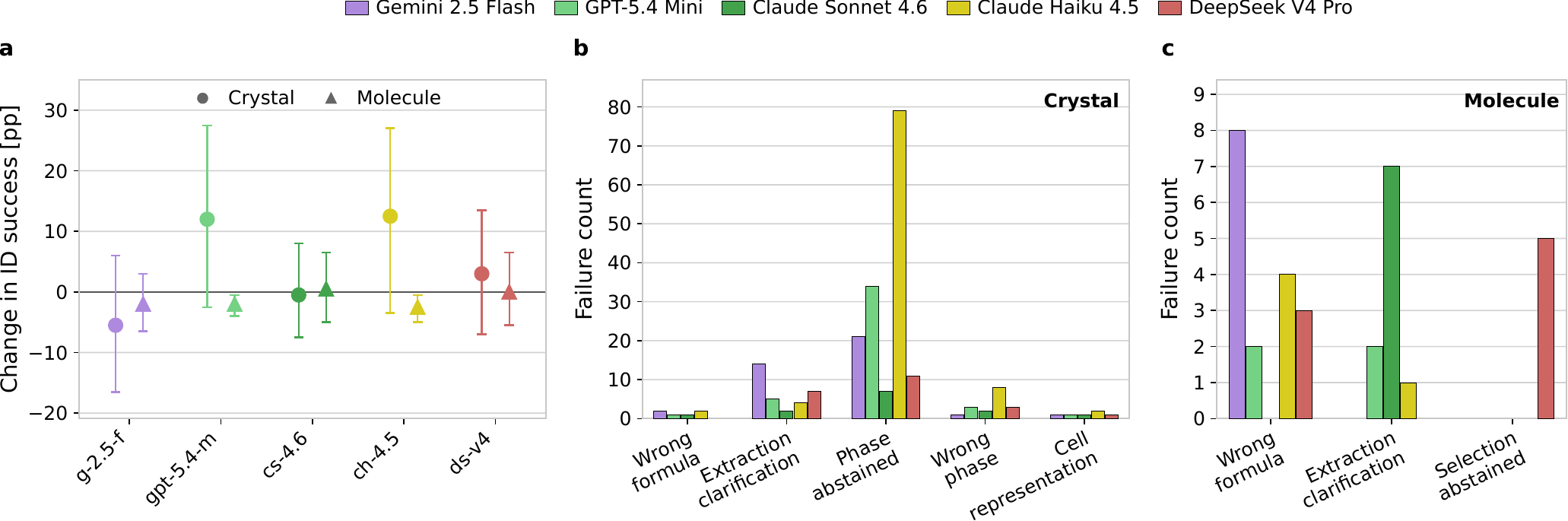}
  \caption{\textbf{Reliability and residual failure mechanisms under standard
  interaction.}
  \textbf{(a)} Change in identification success from the separately
  executed 50-item benchmark to the 200-item benchmark expressed in 
  percentage points (pp).
  Circles and triangles denote crystals and molecules,
  respectively, and colors identify models. Error bars show 95\% bootstrap
  confidence intervals.
  \textbf{(b,c)} Counts of crystal and molecular failure
  mechanisms, respectively. Phase and selection abstentions denote cases in
  which no structure is returned because the remaining identity is considered
  ambiguous.}
  \label{fig:si_standard_reliability}
\end{figure}

The main-text reliability analysis uses minimal interaction, in which ADaM returns
the most defensible candidate while marking assumption-dependent selections for
review. By contrast, standard interaction withholds the structure when the available
information does not distinguish between materially different candidates.
Supplementary Figure~\ref{fig:si_standard_reliability} repeats the 50- and 200-item
comparisons under this more conservative policy to determine whether the
conclusions concerning benchmark size and residual failure mechanisms depend on
the interaction mode.

The benchmark-size comparison in Supplementary Figure~\ref{fig:si_standard_reliability}a
does not establish a systematic change in crystal performance. The only
statistically resolved changes are small decreases in molecular success for
GPT-5.4 Mini and Claude Haiku~4.5.
Under standard interaction, the additional crystal failures are dominated by
phase abstentions, particularly for Claude Haiku~4.5, whereas molecular
failures remain sparse and arise mainly during request extraction
(Supplementary Figure~\ref{fig:si_standard_reliability}b,c). Standard interaction therefore
leaves the conclusion concerning benchmark size unchanged, while exposing the
trade-off introduced by conservative ambiguity handling, in which unsupported
phase selection is avoided at the cost of lower crystal database-identity
success.

\clearpage
\section{Repeated-call robustness and model settings}
\label{sec:si_robustness}

The supplementary analyses associated with the repeated-call benchmark resolve
token consumption by workflow stage and test the sensitivity of identification
performance to the requested sampling temperature and the Gemini~2.5 Flash
thinking configuration.

\subsection{Stage-resolved token consumption}

\begin{figure}[ht]
  \centering
  \includegraphics[width=\linewidth]{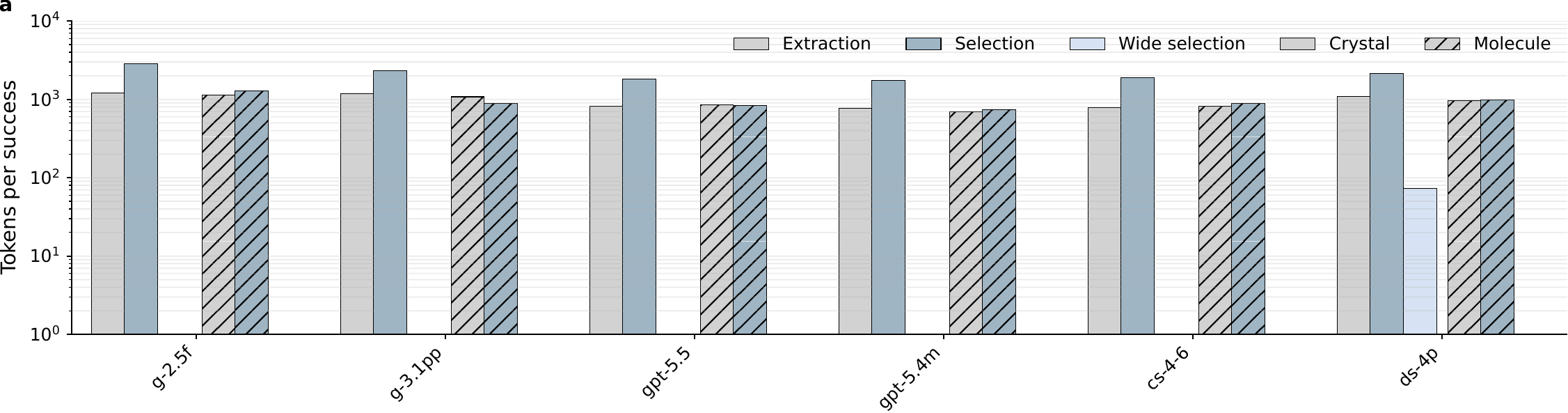}
  \caption{\textbf{Stage-resolved token consumption in the repeated-call
  benchmark.} Tokens are separated into extraction, selection, and
  wide-selection calls. For each model, domain, and repeat, the tokens consumed
  by all calls at a given stage are divided by the number of successful
  identifications. The bars show the mean across the ten repeats. Solid and
  hatched bars denote crystals and molecules, respectively, and the vertical
  axis is logarithmic.}
  \label{fig:si_robustness_tokens}
\end{figure}

Consistent with the main-text cost analysis, the higher crystal token use
arises primarily during candidate selection, reflecting the longer crystal
candidate lists.

\clearpage
\subsection{Sampling temperature and thinking mode}

\begin{figure}[ht]
  \centering
  \includegraphics[width=\linewidth]{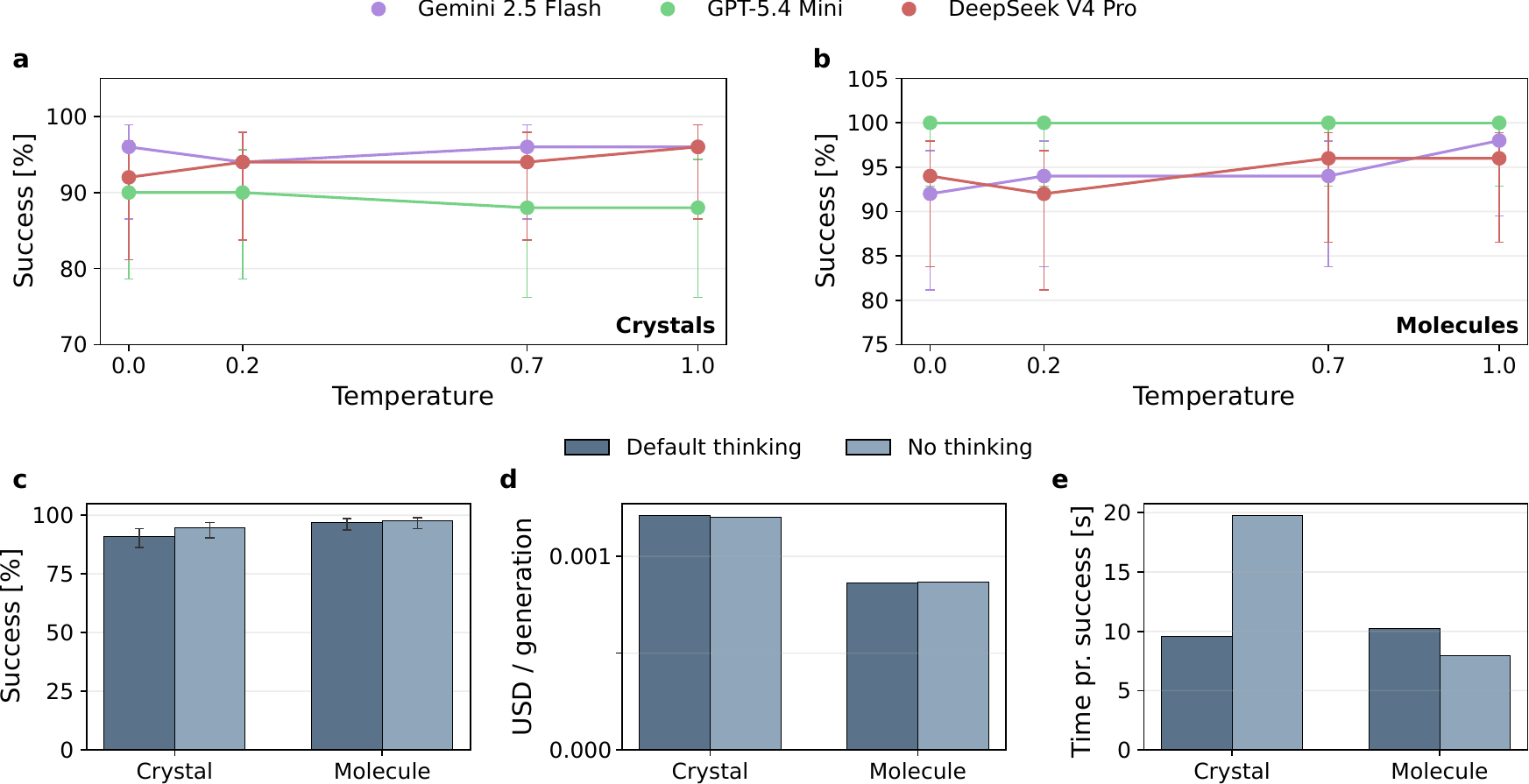}
  \caption{\textbf{Sensitivity to the
  requested reasoning temperature and Gemini~2.5 Flash thinking mode.}
  \textbf{(a,b)} Identification success for crystals and molecules as a
  function of the reasoning temperature. Error bars show 95\% Wilson score intervals.
  \textbf{(c)} Identification success for Gemini~2.5 Flash on 200 crystal and
  200 molecular requests under the default thinking configuration and with
  thinking disabled. Error bars show 95\% Wilson score intervals.
  \textbf{(d)} Mean language-model API cost per completed workflow.
  \textbf{(e)} Total processing time divided by the number of successful
  identifications.}
  \label{fig:si_model_settings}
  \label{fig:si_temperature}
  \label{fig:si_disable_thinking}
\end{figure}

Across the tested temperatures, success rates remain within overlapping Wilson
intervals and show no consistent monotonic trend. Disabling thinking changes 15
crystal requests from failure to success, compared with eight in the opposite
direction, with corresponding molecular counts of six and five. The mean cost per completed
workflow is nearly unchanged, whereas the time per success increases for
crystals and decreases for molecules when thinking is disabled.

\clearpage
\section{API cost and ambiguity handling}
\label{sec:si_ambiguity}

\begin{figure}[ht]
  \centering
  \includegraphics[width=\linewidth]{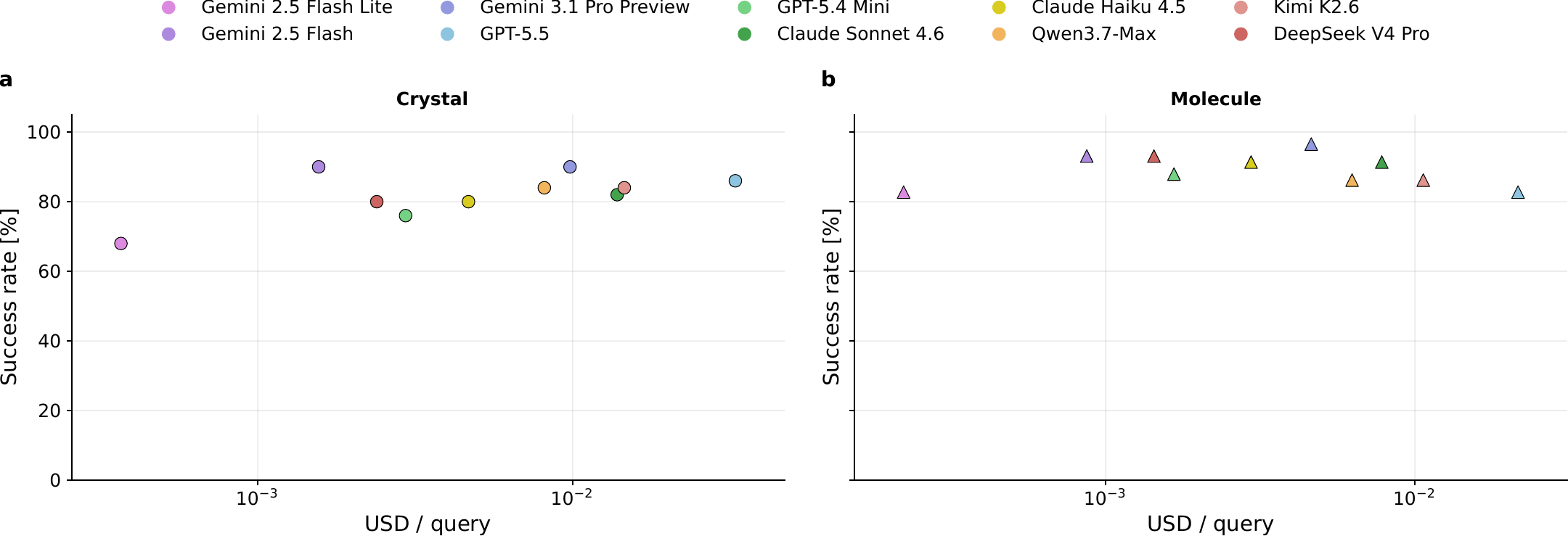}
  \caption{\textbf{Behaviour-appropriate success versus mean language-model API cost in the standard-interaction ambiguity benchmark.} Each point represents one model evaluated on 50 crystal or 58 molecular requests. Mean costs use the model-specific input- and output-token prices in Supplementary Table~\ref{tab:si_models}.}
  \label{fig:si_ambiguity_success_cost}
\end{figure}

Supplementary Figure~\ref{fig:si_ambiguity_success_cost} compares behaviour-appropriate success
with the mean language-model API cost per request. Each point summarizes all 50
crystal or 58 molecular requests for one model, and the token prices are given
in Supplementary Table~\ref{tab:si_models}. Spearman rank correlation across models gives
$\rho=0.489$ for crystals and $\rho=-0.223$ for molecules. 
The comparison therefore provides no consistent evidence that higher API cost
predicts safer ambiguity handling.

\section{Prompt templates}
\label{sec:si_prompts}

The exact prompt templates used in the benchmarks are supplied as Jinja2
(\texttt{.j2}) files with the publication. ADaM uses a shared
extraction template, \path{formula_extraction.j2}, followed by the
domain-specific candidate-selection template \path{phase_selection.j2} for
crystals or \path{molecule_candidate_selection.j2} for molecules. The
direct-generation benchmarks use \path{material_identification.j2} and
\path{molecule_direct_identification.j2}, respectively.

\bibliographystyle{rsc}
\bibliography{llm_atomistic_configurations_refs}